\documentclass[journal]{IEEEtran}
\usepackage{amsmath,amsfonts}
\usepackage{algorithmic}
\usepackage{algorithm}
\usepackage{array}
\usepackage[caption=false,font=normalsize,labelfont=sf,textfont=sf]{subfig}
\usepackage{textcomp}
\usepackage{stfloats}
\usepackage{url}
\usepackage{verbatim}
\usepackage{graphicx}
\usepackage{cite}
\usepackage{amssymb}
\usepackage{color}
\usepackage{booktabs}

\begin{document}

\title{RSS: Rotation Source Separation}

\author{Tharinda Navarathne,
        Sachintha Adhikari,
        Nadeera Meghapathirana,
        Roshan Godaliyadda,~\IEEEmembership{Senior Member,~IEEE},
        and Parakrama Ekanayake,~\IEEEmembership{Senior Member,~IEEE}        \thanks{
Tharinda Navarathne is with Farbe Technologies (Pvt.) Ltd. and the Department of Electrical and Electronic Engineering, University of Peradeniya, Sri Lanka (e-mail: tharinda@farbetechnologies.ai).
}
\thanks{
Sachintha Adhikari, Nadeera Meghapathirana are with the Department of Electrical and Electronic Engineering, University of Peradeniya, Sri Lanka (e-mail: e20006@eng.pdn.ac.lk; nt.meghapathirana@gmail.com).
}
\thanks{
Roshan Godaliyadda and Parakrama Ekanayake are with the Department of Electrical and Electronic Engineering and the Multidisciplinary AI Research Center (MARC), University of Peradeniya, Peradeniya, Sri Lanka (e-mail: roshang@eng.pdn.ac.lk, mpb.ekanayake@ee.pdn.ac.lk).
}}

\markboth{}
{Navarathne \MakeLowercase{\textit{et al.}}:
RSS: Rotation Source Separation}

\maketitle
\raggedbottom

\begin{abstract}

Misalignment between source and measurement axes is a common problem in rotational measurements such as those of inertial measurement units (IMUs). This paper introduces Rotation Source Separation (RSS) to recover latent rotations compounded about mutually orthogonal axes and observed through an unknown misaligned orthonormal frame. Using unit quaternions, RSS expresses the quaternion vector component in the source and observer bases, yielding a linear change of basis constrained to the special orthogonal group $\mathrm{SO}(3)$, this enables the application of blind source separation (BSS) principles for source separation. The separation matrix can be parameterized by three parameters which can be estimated using distinguishing source properties. Here, inter-source cross-correlation defines the criterion for mutually uncorrelated sources, and particle swarm optimization (PSO) was used due to RSS being a non-convex optimization problem. Evaluation across 200 synthetic cases spanning four signal families representative of practical rotational motions shows lower reconstruction errors and higher source correlations than the evaluated BSS algorithms. QArm robot IMU recordings demonstrate similar improvements. In a single-participant gait study, a pipeline combining RSS, drift filtering, and inverse kinematics achieves an aggregate correlation of $0.85$ with a normative optical template, compared with $0.73$ for the filtered baseline. These results support the feasibility of RSS to be used to obtain latent rotation source signals from misaligned observer signals.

\end{abstract}


\section{Introduction}
\label{sec:introduction}

\IEEEPARstart{R}{otational} measurements are integral to the analysis of natural and engineered systems involving rotational motion, including human movement, robotic systems, and rotating mechanical systems \cite{vitali2020frames,fan2022misalignment,zhu2023shoulder,yang2024bssreview}. Such measurements are commonly represented relative to sensor, body, anatomical, or machine-fixed coordinate frames \cite{cereatti2024isb,fang2023imu,vitali2020frames}. An IMU estimates orientation by integrating angular velocity measurements, producing a time varying rotation that is expressed in its own coordinate frame. This frame is not physically attached to any biomechanically or mechanically meaningful axis. Therefore, the measured rotation is a mixture of rotations about multiple underlying axes of interest. When several independent rotational degrees of freedom act simultaneously about mutually orthogonal source axes, the IMU observes only the compounded resultant rotation projected onto its own misaligned measurement frame. Rotation Source Separation (RSS) aims to separate and recover the individual rotational components from measurements in which they are mixed together.

The RSS problem arises whenever a rigid body or joint undertakes simultaneous rotations about multiple axes that are not aligned with the sensor frame. In human motion data collections, IMUs are mostly mounted on limb segments to estimate joint kinematics \cite{cereatti2024isb,fang2023imu,GarcadeVilla2023,luchenghong2023handjoint}. Since sensor placements cannot be perfectly aligned with anatomical axes, the measured rotations contain contributions from all degrees of freedom of the joint, making it difficult to isolate clinically meaningful motion components \cite{fan2022misalignment,zhu2023shoulder}. Accurate reconstruction therefore, depends on frame alignment, as sensor to segment misalignment and unknown rotational offsets can introduce errors in the estimated motion \cite{fan2022misalignment,zhu2023shoulder,qiu2021calibration}. Similar issues occur in robotic systems, where the orientation of the end effector reflects the combined rotations of multiple joints. In industrial machinery, IMU measurements may also contain a mixture of rotational motions caused by different mechanical components. In each setting, sensor misalignment and offset rotations affect the identification of individual rotation components. These real world applications emphasize the requirement of a proper RSS method to separate the mixed rotational measurements and recover the underlying motions \cite{qiu2021calibration,Song2023robotic}.

The impact of rotational source mixing is severe in wearable motion capture (MOCAP) systems, because they rely on IMUs to reconstruct joint angles and estimate the full three dimensional orientation of each body segment \cite{cereatti2024isb,fang2023imu}. For IMU-based human motion assessment, joint internal/external rotation and inversion/eversion measurements are particularly important for injury-risk and stability assessments. These motions are more sensitive to sensor misalignment because they typically involve smaller angular movements that can be affected by unwanted contributions from the dominant flexion motion \cite{fan2022misalignment,zhu2023shoulder}. Although functional calibration procedures or optimization-based frame estimation address misalignment in current MOCAP pipelines \cite{vitali2020frames,cereatti2024isb}, they do not recover the time varying constituent rotations from a dynamically mixed observation.

The inability to separate mixed rotational signals from IMU measurements remains a major challenge for wearable MOCAP systems used in gait assessment, rehabilitation, injury risk evaluation, prosthetics, and sports biomechanics \cite{GarcadeVilla2023,luchenghong2023handjoint}.

This paper considers a distinct inverse problem: multiple time varying rotations about mutually orthogonal source axes are compounded into a resultant rotation and observed through a differently oriented orthonormal measurement frame. Classical blind source separation (BSS) and independent component analysis (ICA) recover latent signals by exploiting independence, non-Gaussianity, or second-order statistics, typically under linear mixture models \cite{comon1994ica,cardoso1998bss,hyvarinen2000ica}. Quaternion ICA and related quaternionic formulations provide structured multicomponent separation \cite{zarzoso2001quaternion,via2011quaternion,javidi2011quaternion,borowicz2020orthogonal}, but these approaches do not directly solve the RSS problem. Compounded spatial rotations obey noncommutative rotational composition, while the transformation between right-handed orthonormal frames belongs to the proper-orthogonal group $\mathrm{SO}(3)$ \cite{kim2023rotations,shuster1993survey}. Hence, an unrestricted Euclidean linear-mixture model does not directly encode either the physical composition of the rotations or the geometric constraint on the source--observer transformation. Sensor calibration and sensor to segment alignment methods, on the other hand, mainly correct fixed rotational offsets rather than separating the individual rotations within a combined motion, and most of them require specific calibration movements \cite{vitali2020frames,cereatti2024isb}. Therefore, existing approaches in blind source separation and motion capture calibration do not fully address the RSS problem. In particular, a method is needed that considers the physical constraints of 3D rotations, works without predefined calibration movements, and recovers the individual rotational components over time.

RSS represents the common resultant rotation using a unit quaternion and expresses its vector component in the source and observer bases, yielding an $\mathrm{SO}(3)$-constrained linear change of basis from which candidate source angles are reconstructed. The unknown transformation is then estimated using a loss derived from assumed source properties. In this paper, mutually uncorrelated sources are considered and inter-source cross-correlation defines the separation objective. Because this objective is nonlinear and nonconvex, particle swarm optimization (PSO) \cite{kennedy1995pso} is employed, following prior PSO-based BSS approaches using statistical-dependence and cross-correlation criteria \cite{gao2004pso,zi2022crosscorrelation}. RSS is evaluated on four heterogeneous synthetic rotational-source families under randomized source--observer geometries and on robotic-arm measurements. Recovery is quantified by absolute source correlation and normalized root-mean-square error (NRMSE). A demonstration of how RSS can be used for gait signal extraction is also provided.

The main contributions of this paper are:
\begin{enumerate}
    \setlength{\itemsep}{0pt}
    \setlength{\parskip}{0pt}
    \setlength{\parsep}{0pt}

    \item Formulation of RSS for recovering latent rotational components from misaligned rotational observations.

    \item A quaternion-based $\mathrm{SO}(3)$-constrained linear
    source--observer transformation, in which the proper orthogonality of the separation matrix yields a three-parameter correlation based separation framework.

    \item Synthetic validation across diverse rotational signals and
    randomized source--observer geometries, with a practical validation using a QArm robotic arm platform.

    \item A real world application of RSS for gait angle extraction.
\end{enumerate}

The remainder of this paper is organized as follows.
Section~II reviews related work.
Section~III defines the rotational source observer model,
and Section~IV derives the proposed RSS algorithm.
Sections~V--VII present the simulation, QArm, and human gait
experiments. Section~VIII discusses the findings
and limitations, and Section~IX concludes the paper.

\section{Related Work}

\subsection{Frame Misalignment in Rotational Measurement}
In robotics applications, misalignment between the sensor and the mechanism has been estimated using hand-eye calibration, which solves the relative transformation from paired rotational motions \cite{Tsai1989,WangHandEyeCalibration2023}. In visual-inertial systems, relative sensor orientations and offset rotations are estimated using calibration approaches \cite{Zhang2016CamerasAI,qiu2021calibration}. In motion capture applications, sensor calibration and sensor-to-segment alignment methods are commonly used to estimate the rotational difference between the sensor frame and the anatomical or technical frame \cite{vitali2020frames,cereatti2024isb,fang2023imu}.

Although these methods estimate or correct frame misalignment, they generally require reference information such as paired motion, additional sensors, predefined reference frames, or geometrical relationships \cite{Yi2025IMUjointvectorcal,Song2023robotic}. They primarily focus on estimating the rotation between the coordinate frames rather than recovering the constituent rotational components from mixed signals when the sensor alignment is unknown.

\subsection{Rotational Mixing in Wearable Motion Capture}
Wearable motion capture systems estimate joint kinematics from
inertial measurements expressed in sensor and anatomical frames~\cite{cereatti2024isb,fang2023imu,vitali2020frames}.
Fan et al.~\cite{fan2022misalignment} confirmed that sensor-to-segment misalignment affects joint-angle estimation, particularly secondary knee rotations. Related effects have also been investigated for shoulder kinematics~\cite{zhu2023shoulder}.

These studies characterize misalignment effects and sensor-to-segment alignment, motivating a complementary approach that recovers constituent rotations without assuming known sensor-to-source alignment.

\subsection{Blind Source Separation and Related Approaches}
Blind source separation (BSS), particularly independent component analysis (ICA), provides a statistical framework for recovering latent sources from their mixtures~\cite{comon1994ica,cardoso1998bss,hyvarinen2000ica}.
Representative algorithms include Infomax~\cite{bell1995infomax}, FastICA~\cite{hyvarinen2000ica}, and JADE~\cite{cardoso1998bss}. Second-order methods such as SOBI exploit temporal correlation structure~\cite{belouchrani1997sobi}, with established extensions based on equivariant adaptation and convolutive mixtures \cite{cardoso1996easi,brendel2023convolutive}. Methods such as quaternion independent component analysis (QICA) use the mathematical properties of quaternions to separate signals from multiple channels \cite{zarzoso2001quaternion,via2011quaternion,javidi2011quaternion,borowicz2020orthogonal}. However, these methods generally treat the mixing process as an unconstrained quaternion-valued linear transformation. They do not consider the physical rotation constraints described by the special orthogonal group $\mathrm{SO}(3)$, which defines the relationship between the source and measurement frames.

BSS has also been applied to vibration and acoustic signals produced by rotating machinery \cite{Gelle2003BSS,klein2017rotating,yang2024bssreview}, while recent approaches exploit physical rotation to assist acoustic source separation and localization \cite{seo2023ross,hu2024rotating}. These applications concern mixtures of vibration or acoustic signals, rather than the separation of constituent physical rotations.
\section{Rotational Source-Observer Model}
\label{sec:rot_model}

\begin{figure}[!tbp]
\centerline{\includegraphics[width=1.0\columnwidth]{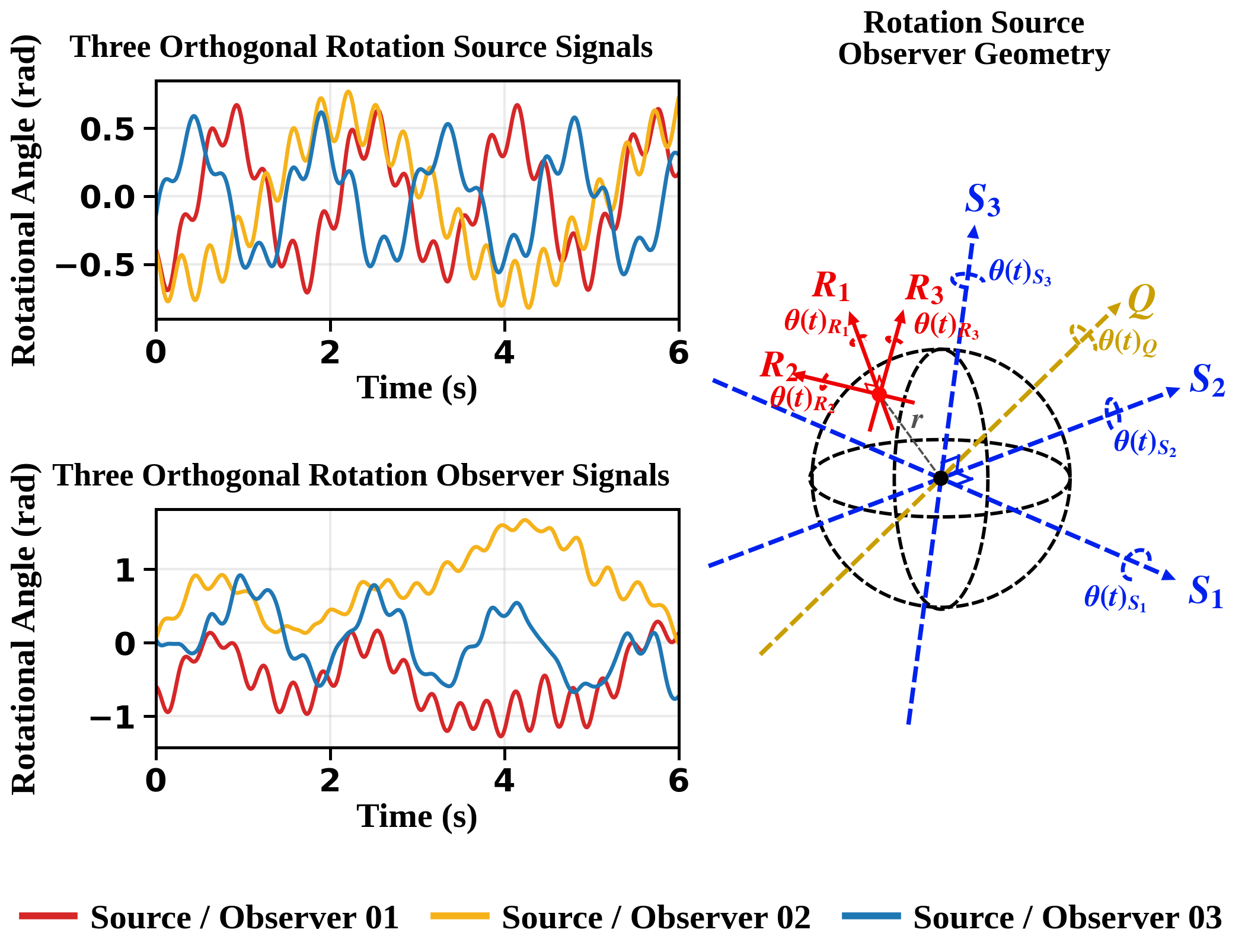}}
\caption{\footnotesize Rotational source, observer model with three sources and observers having orthonormal axes of rotation}
\label{fig:rotational_model}
\end{figure}

The general rotational source-observer model considered in this paper is illustrated in Fig.~\ref{fig:rotational_model}. Three distinct rotational sources act about the axes $S_1$, $S_2$, and $S_3$ with time-varying angles $\theta(t)_{S1}$, $\theta(t)_{S2}$, and $\theta(t)_{S3}$. Their compounded action produces a resultant rotation about $Q$ with angle $\theta(t)_Q$. This rotation is observed by three rotational observers with the misaligned orthogonal axes of rotational measurement $R_1$, $R_2$, and $R_3$, producing the mixed measurements $\theta(t)_{R1}$, $\theta(t)_{R2}$, and $\theta(t)_{R3}$.

The objective of the rotational source separation problem is to recover the underlying source rotations $\theta(t)_{S1}$, $\theta(t)_{S2}$, and $\theta(t)_{S3}$ from the mixed observer measurements $\theta(t)_{R1}$, $\theta(t)_{R2}$, and $\theta(t)_{R3}$, despite the geometric misalignment between the source and observer axes.

\section{Rotation Source Separation Algorithm}
\label{sec:rmd}

\subsection{Quaternion Representation of Rotations}

Consider the following component form of a quaternion representing a $\theta_{u_i}$ rotation about an axis $\hat{\mathbf{u}}_i$:

\begin{equation}
    q_{u_i}
    =
    \cos\left(\frac{\theta_{u_i}}{2}\right)
    +
    \hat{\mathbf{u}}_i
    \sin\left(\frac{\theta_{u_i}}{2}\right)
\end{equation}

Let
\begin{equation}
    C_{u_i}
    =
    \cos\left(\frac{\theta_{u_i}}{2}\right),
    \qquad
    S_{u_i}
    =
    \sin\left(\frac{\theta_{u_i}}{2}\right)
\end{equation}

Then,
\begin{equation}
    q_{u_i}
    =
    C_{u_i}
    +
    S_{u_i}\hat{\mathbf{u}}_i
\end{equation}

Thus, a compounded rotation $q_Q$ resulting from three separate rotations around three axes, as shown in Fig.~\ref{fig:rotational_model}, can be written as,

\begin{equation}
\begin{aligned}
    q_Q
    &=
    q_{u_3} \otimes q_{u_2} \otimes q_{u_1}
    \\
    q_Q
    &=
    \left(C_{u_3} + \hat{\mathbf{u}}_3 S_{u_3}\right)
    \left(C_{u_2} + \hat{\mathbf{u}}_2 S_{u_2}\right)
    \left(C_{u_1} + \hat{\mathbf{u}}_1 S_{u_1}\right)
\end{aligned}
\end{equation}

Since the complex unit vectors
$\hat{\mathbf{u}}_1 \perp \hat{\mathbf{u}}_2 \perp \hat{\mathbf{u}}_3$
are orthonormal basis a pure-imaginary quaternion subspace,

\begin{equation}
\begin{aligned}
    \hat{\mathbf{u}}_1^2
    &=
    \hat{\mathbf{u}}_2^2
    =
    \hat{\mathbf{u}}_3^2
    =
    -1,\\
    \hat{\mathbf{u}}_1 \hat{\mathbf{u}}_2
    &=
    \hat{\mathbf{u}}_3,
    \hat{\mathbf{u}}_2 \hat{\mathbf{u}}_3
    =
    \hat{\mathbf{u}}_1,
    \hat{\mathbf{u}}_3 \hat{\mathbf{u}}_1
    =
    \hat{\mathbf{u}}_2
\end{aligned}
\end{equation}

Thus, we obtain

\begin{equation}
\begin{aligned}
    q_Q
    ={}&
    \left(
        C_{u_3} C_{u_2} C_{u_1}
        +
        S_{u_3} S_{u_2} S_{u_1}
    \right)
    \\
    &+
    \left(
        C_{u_3} C_{u_2} S_{u_1}
        -
        S_{u_3} S_{u_2} C_{u_1}
    \right)
    \hat{\mathbf{u}}_1
    \\
    &+
    \left(
        C_{u_3} S_{u_2} C_{u_1}
        +
        S_{u_3} C_{u_2} S_{u_1}
    \right)
    \hat{\mathbf{u}}_2
    \\
    &+
    \left(
        S_{u_3} C_{u_2} C_{u_1}
        -
        C_{u_3} S_{u_2} S_{u_1}
    \right)
    \hat{\mathbf{u}}_3,
    \\
    q_Q
    =&
    w_u
    +
    x_u \hat{\mathbf{u}}_1
    +
    y_u \hat{\mathbf{u}}_2
    +
    z_u \hat{\mathbf{u}}_3
\end{aligned}
\end{equation}

where

\begin{equation}
\begin{aligned}
    w_u
    =
    C_{u_3} C_{u_2} C_{u_1}
    +
    S_{u_3} S_{u_2} S_{u_1},
    \\
    x_u
    =
    C_{u_3} C_{u_2} S_{u_1}
    -
    S_{u_3} S_{u_2} C_{u_1},
    \\
    y_u
    =
    C_{u_3} S_{u_2} C_{u_1}
    +
    S_{u_3} C_{u_2} S_{u_1},
    \\
    z_u
    =
    S_{u_3} C_{u_2} C_{u_1}
    -
    C_{u_3} S_{u_2} S_{u_1}
\end{aligned}
\end{equation}

\subsection{Linear Mixture Model}

Considering the rotational sources and observers in Fig.~\ref{fig:rotational_model}, both the sources and observers represent the same resultant rotation $\theta(t)_Q$ about the axis $Q$. Therefore,

\begin{equation}
\begin{aligned}
    q_Q
    &=
    q_{S3} \otimes q_{S2} \otimes q_{S1} \\
    &=
    q_{R3} \otimes q_{R2} \otimes q_{R1}.
\end{aligned}
\end{equation}

Hence,

\begin{equation}
\begin{aligned}
    w_Q + \hat{\mathbf{V}}_Q
    &=
    w_S
    +
    x_S \hat{\mathbf{S}}_1
    +
    y_S \hat{\mathbf{S}}_2
    +
    z_S \hat{\mathbf{S}}_3 \\
    &=
    w_R
    +
    x_R \hat{\mathbf{R}}_1
    +
    y_R \hat{\mathbf{R}}_2
    +
    z_R \hat{\mathbf{R}}_3.
\end{aligned}
\end{equation}

Here $\hat{\mathbf{V}}_Q$, $\hat{\mathbf{V}}_S$ and $\hat{\mathbf{V}}_R$ are the vector (pure-imaginary) quaternion components of $q_Q$, $q_S$ and $q_R$. Considering the equality of the scalar and vector components,

\begin{equation}
\begin{aligned}
    w_Q &= w_S = w_R, \\
    \hat{\mathbf{V}}_Q
    &=
    \hat{\mathbf{V}}_S
    =
    \hat{\mathbf{V}}_R.
\end{aligned}
\end{equation}

Therefore, the components $x_S$, $y_S$, and $z_S$ can be obtained by taking the corresponding dot products. For $x_S$,

\begin{equation}
\begin{aligned}
    x_S
    &=
    \left(
        \hat{\mathbf{S}}_1 \cdot \hat{\mathbf{R}}_1
    \right)x_R
    +
    \left(
        \hat{\mathbf{S}}_1 \cdot \hat{\mathbf{R}}_2
    \right)y_R
    +
    \left(
        \hat{\mathbf{S}}_1 \cdot \hat{\mathbf{R}}_3
    \right)z_R.
\end{aligned}
\end{equation}

Similar equations can be obtained for $y_S$ and $z_S$, giving

\begin{equation}
\begin{bmatrix}
    x_S \\
    y_S \\
    z_S
\end{bmatrix}
=
\underbrace{
\begin{bmatrix}
    \hat{\mathbf{S}}_1 \cdot \hat{\mathbf{R}}_1 &
    \hat{\mathbf{S}}_1 \cdot \hat{\mathbf{R}}_2 &
    \hat{\mathbf{S}}_1 \cdot \hat{\mathbf{R}}_3
    \\
    \hat{\mathbf{S}}_2 \cdot \hat{\mathbf{R}}_1 &
    \hat{\mathbf{S}}_2 \cdot \hat{\mathbf{R}}_2 &
    \hat{\mathbf{S}}_2 \cdot \hat{\mathbf{R}}_3
    \\
    \hat{\mathbf{S}}_3 \cdot \hat{\mathbf{R}}_1 &
    \hat{\mathbf{S}}_3 \cdot \hat{\mathbf{R}}_2 &
    \hat{\mathbf{S}}_3 \cdot \hat{\mathbf{R}}_3
\end{bmatrix}
}_{\mathbf{A}}
\begin{bmatrix}
    x_R \\
    y_R \\
    z_R
\end{bmatrix}.
\label{eq:mixing matrix}
\end{equation}

Let $\mathbf{v}_u(t)=[x_u(t),y_u(t),z_u(t)]^\top$,
$u\in\{S,R\}$. The observer components are computed
samplewise from the measured angles using the quaternion
expansion above. The relation
$\mathbf{v}_S(t)=\mathbf{A}\mathbf{v}_R(t)$ is an exact
change of coordinates of the resultant quaternion vector
part. Rotational composition and source-angle reconstruction
retain their nonlinear forms. The relative frame orientation
is assumed constant over the analyzed interval, so the same
$\mathbf{A}$ applies to every sample.

\subsection{Source Angle Reconstruction}

For each candidate $\mathbf{A}$, set
$\mathbf{v}_S(t)=\mathbf{A}\mathbf{v}_R(t)$ and
$w_S(t)=w_R(t)$. Inverting the same ordered composition
$q_{u3}\otimes q_{u2}\otimes q_{u1}$ gives the source
angles below, with the middle angle on its principal
branch $[-\pi/2,\pi/2]$:

\begin{align}
\theta_{S1}
 &= \operatorname{atan2}\!\left(
  2(w_s x_s+y_s z_s),\,
  1-2(x_s^2+y_s^2)\right),
 \label{eq:thet_s1}\\
\theta_{S2}
 &= \sin^{-1}\!\left[2(w_s y_s-z_s x_s)\right],
 \label{eq:thet_s2}\\
\theta_{S3}
 &= \operatorname{atan2}\!\left(
  2(w_s z_s+x_s y_s),\,
  1-2(y_s^2+z_s^2)\right).
 \label{eq:thet_s3}
\end{align}

\subsection{Proper Orthogonality of the Separation Matrix}

The source--observer transformation in \eqref{eq:mixing matrix} is constructed from dot products between the axes of two orthonormal coordinate frames. Define the source- and observer-frame matrices as
\begin{equation}
\mathbf S=[\hat{\mathbf s}_1,\hat{\mathbf s}_2,\hat{\mathbf s}_3],\quad
\mathbf R=[\hat{\mathbf r}_1,\hat{\mathbf r}_2,\hat{\mathbf r}_3].
\label{eq:supp_frames}
\end{equation}
The $(i,j)$-th entry of the separation matrix is
$A_{ij}=\hat{\mathbf s}_i^{\mathsf T}\hat{\mathbf r}_j$.
Consequently,
\begin{equation}
\mathbf A=\mathbf S^{\mathsf T}\mathbf R. \label{eq:supp_transform}
\end{equation}
Under the assumed right-handed orthonormal-frame model,
$\mathbf S,\mathbf R\in\mathrm{SO}(3)$; hence
$\mathbf S\mathbf S^{\mathsf T}=\mathbf R^{\mathsf T}\mathbf R=\mathbf I_3$
and $\det(\mathbf S)=\det(\mathbf R)=1$. It follows that
\begin{align}
\mathbf A^{\mathsf T}\mathbf A
 &=\mathbf R^{\mathsf T}\mathbf S\mathbf S^{\mathsf T}\mathbf R
 =\mathbf I_3, \label{eq:supp_orth}\\
\det\mathbf A
 &=\det(\mathbf S^{\mathsf T})\det(\mathbf R)=1.
\label{eq:supp_det}
\end{align}

Therefore $\mathbf A\in\mathrm{SO}(3)$, establishing that the physical source--observer change of basis is proper orthogonal. This geometric constraint allows $\mathbf A$ to be represented using three rotation parameters rather than nine independently estimated matrix entries. The rotation-vector parameterization introduced below preserves this constraint throughout optimization. Every proper rotation admits an axis--angle representation with $\|\boldsymbol\omega\|_2\le\pi$. Since this ball is contained within the search region $[-\pi,\pi]^3$, the chosen domain covers all admissible source--observer orientations, although the rotation-vector representation is not unique.

\subsection{Proper-Orthogonal Separation-Matrix Constraint}

It can be proven that the above $A$ matrix is a proper orthogonal matrix. Rather than optimizing its nine entries independently, the separation matrix was parameterized using a three-dimensional rotation vector $\boldsymbol{\omega}\in\mathbb{R}^{3}$:
\begin{equation}
A(\boldsymbol{\omega})
=
\exp\!\left([\boldsymbol{\omega}]_{\times}\right),
\end{equation}
where $[\boldsymbol{\omega}]_{\times}$ is the skew-symmetric
cross-product matrix satisfying
$[\boldsymbol{\omega}]_{\times}^{\mathsf T}
=-[\boldsymbol{\omega}]_{\times}$. It follows that
\begin{equation}
A^{\mathsf T}A
=
\exp\!\left(-[\boldsymbol{\omega}]_{\times}\right)
\exp\!\left([\boldsymbol{\omega}]_{\times}\right)
=
I_3.
\end{equation}
Furthermore,
\begin{equation}
\det(A)
=
\exp\!\left(
\operatorname{tr}([\boldsymbol{\omega}]_{\times})
\right)
=
1,
\end{equation}
because the trace of a skew-symmetric matrix is zero. Hence,
$A(\boldsymbol{\omega})\in\mathrm{SO}(3)$ for every
$\boldsymbol{\omega}$ \cite{murray2017mathematical}.

In the RSS implementation, the optimizer therefore updated only the
three components of $\boldsymbol{\omega}$, and the corresponding
matrix was constructed at each objective evaluation using Rodrigues'
formula:
\begin{equation}
A
=
I_3
+
\frac{\sin\theta}{\theta}[\boldsymbol{\omega}]_{\times}
+
\frac{1-\cos\theta}{\theta^2}
[\boldsymbol{\omega}]_{\times}^{2},
\qquad
\theta=\|\boldsymbol{\omega}\|_2.
\end{equation}

For $\theta>0$, $\boldsymbol{\omega}/\theta$ specifies the
rotation axis and $\theta$ the rotation angle in radians.
Rodrigues' formula is the closed-form evaluation of the
matrix exponential. At $\theta=0$, the continuous limits
$\sin\theta/\theta\to1$ and
$(1-\cos\theta)/\theta^2\to1/2$ give
$\mathbf{A}=\mathbf{I}_3$.

\subsection{Loss Function and Optimization}

For each candidate $\mathbf{A}$, collect the reconstructed
source-angle samples in
$\boldsymbol{\Theta}_S(\mathbf{A})
\in\mathbb{R}^{3\times N}$, with one source per row.
Subtract each row's temporal mean to obtain
$\overline{\boldsymbol{\Theta}}_S$ and define
\begin{equation}
\begin{aligned}
\mathbf{C}_S
    &= \frac{1}{N}\overline{\boldsymbol{\Theta}}_S
       \overline{\boldsymbol{\Theta}}_S^\top,\\
\mathbf{D}_S
    &= \operatorname{diag}
       (C_{S,11},C_{S,22},C_{S,33}),\\
\mathbf{R}_s(\mathbf{A})
    &= \mathbf{D}_S^{-1/2}\mathbf{C}_S
       \mathbf{D}_S^{-1/2}.
\end{aligned}
\label{eq:rss-source-correlation}
\end{equation}
Thus, $\mathbf{R}_s$ contains zero-lag Pearson correlation
coefficients, requiring nonzero source variances.
The present criterion assumes mutually uncorrelated
source-angle signals and is evaluated after angle
reconstruction. The objective is
\begin{equation}
\mathcal{L}(\mathbf{A})
    = \frac{1}{3}
      \left\|\operatorname{offdiag}
      \bigl(\mathbf{R}_s(\mathbf{A})\bigr)\right\|_F^2,
\qquad \mathbf{A}\in\mathrm{SO}(3).
\label{eq:rss-loss}
\end{equation}
Here $\operatorname{offdiag}$ sets the diagonal entries
to zero. Each PSO trial evaluates this reconstruction
and correlation pipeline using only the observer data;
ground-truth sources are required only for validation.

The mapping from the rotation vector to the reconstructed
angles and their correlations is nonlinear and nonconvex.
We therefore minimize the objective using particle swarm
optimization (PSO) over
$\Omega=[-\pi,\pi]^3$. For particle $p$ at iteration $k$,
let $\boldsymbol{\omega}_p^{(k)}$ and
$\mathbf{v}_p^{(k)}$ denote its position and velocity,
and let $\mathbf{b}_p^{(k)}$ and $\mathbf{g}^{(k)}$
denote its personal-best and swarm-best positions,
respectively. The updates are
\begin{equation}
\begin{aligned}
\mathbf{v}_p^{(k+1)}
    &= w\mathbf{v}_p^{(k)}\\
    &\quad+c_1\mathbf{r}_{1,p}^{(k)}\odot
    \bigl(\mathbf{b}_p^{(k)}
          -\boldsymbol{\omega}_p^{(k)}\bigr)\\
    &\quad+c_2\mathbf{r}_{2,p}^{(k)}\odot
    \bigl(\mathbf{g}^{(k)}
          -\boldsymbol{\omega}_p^{(k)}\bigr),\\
\boldsymbol{\omega}_p^{(k+1)}
    &=\mathcal{B}_{\Omega}
    \bigl(\boldsymbol{\omega}_p^{(k)}
          +\eta_k\mathbf{v}_p^{(k+1)}\bigr),
\end{aligned}
\label{eq:rss-pso-update}
\end{equation}
where $\odot$ denotes element-wise multiplication,
$\mathbf{r}_{1,p}^{(k)}$ and $\mathbf{r}_{2,p}^{(k)}$
are independent uniform random vectors in $[0,1]^3$,
and $\mathcal{B}_{\Omega}$ denotes the boundary-handling
operation.

The position-step factor decreases exponentially as
\begin{equation}
\eta_k=\eta_0
    \left(\frac{\eta_f}{\eta_0}\right)^{k/(K-1)},
\qquad k=0,\ldots,K-1,
\label{eq:rss-pso-schedule}
\end{equation}
with $\eta_0=10^{-1}$ and $\eta_f=10^{-3}$.
This reduces the displacement associated with a given
particle velocity as the search progresses.

We used 80 particles, $K=1000$ iterations,
$w=0.9$, and $c_1=c_2=1.5$.
One particle was initialized from a fixed
proper-orthogonal matrix $\mathbf{A}_0$, and the
remaining positions were sampled uniformly from
$\Omega$. All initial velocities were zero, and the
random seed was fixed at zero.
Personal-best and swarm-best positions were updated
whenever a lower objective value was found.
After the fixed iteration budget, the algorithm returned
\begin{equation}
\boldsymbol{\omega}^{\star}=\mathbf{g}^{(K)},
\qquad
\mathbf{A}^{\star}
    =\mathbf{A}(\boldsymbol{\omega}^{\star}),
\label{eq:rss-pso-output}
\end{equation}
and reconstructed the source-angle signals using
$\mathbf{A}^{\star}$.
\section{Simulation Experiments}
\label{sec:simulation_experiments}

\subsection{Simulation Data}
\label{subsec:simulation_data}

RSS was evaluated on $200$ reproducible, independently seeded cases,
with $50$ cases per signal family. Each case contained three dense
rotational sources sampled at $f_s=100$~Hz, with record lengths cycling
through $N\in\{720,840,960,1080\}$. The four families
(Fig.~\ref{fig:sim_families}) test distinct temporal structures:

\begin{figure}[!tbp]
  \centering
  \includegraphics[width=\columnwidth]{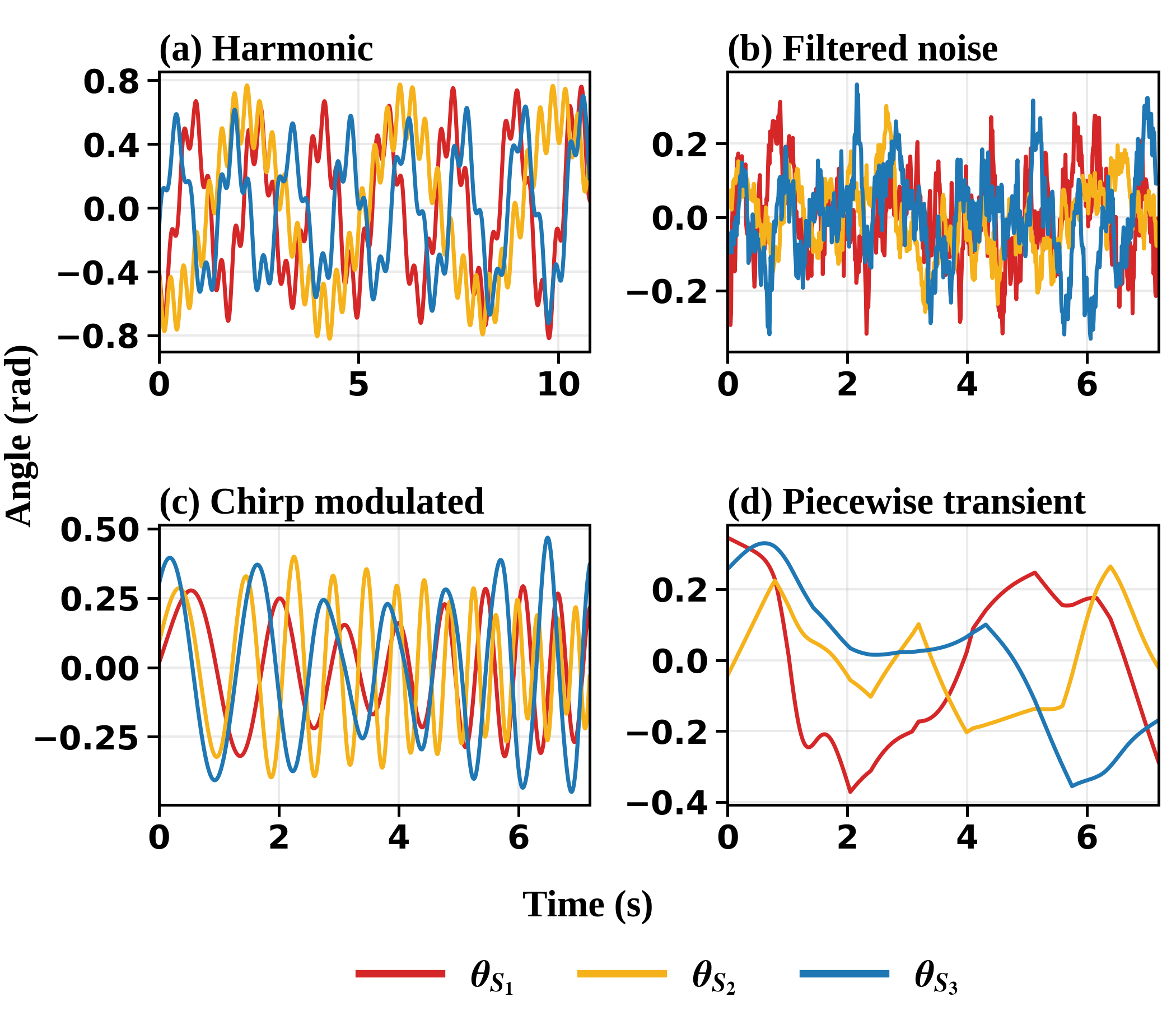}
  \caption{Example decorrelated rotational sources from the
  (a) harmonic, (b) filtered-noise, (c) chirp-modulated, and
  (d) piecewise-transient families.}
  \label{fig:sim_families}
\end{figure}

\emph{Harmonic:} Rhythmic motions such as human walking patterns
were represented by two sinusoids with independently sampled frequencies
$f_{m,1}\sim\mathcal U[0.2,0.9]$~Hz and
$f_{m,2}\sim\mathcal U[1.0,3.2]$~Hz, relative amplitude $0.3$,
and phases $\phi_m$ and $-\phi_m$, where
$\phi_m\sim\mathcal U[-\pi,\pi]$.

\emph{Filtered noise:} Vibrational sources and noisy rotations were represented by stationary Gaussian
AR(1) processes with coefficients
$\alpha_m\sim\mathcal U[0.88,0.985]$, testing separation without
deterministic spectral lines.

\emph{Chirp-modulated:} Transient / startup behaviors
were represented by linear chirps sweeping from
$\mathcal U[0.1,0.7]$ to $\mathcal U[1.1,4.2]$~Hz. A sinusoidal
envelope with offset $0.75$, amplitude $0.25$, and frequency
$\mathcal U[0.05,0.30]$~Hz introduced amplitude variation.

\emph{Piecewise transient:} Disjointed point-to-point rotations such as robotic motions were represented by linear interpolation through $6$--$10$
uniformly spaced knots with values in $[-1,1]$, plus $2$--$5$ Gaussian
bursts. Burst amplitudes, centres, and widths were sampled uniformly
from $[-0.8,0.8]$, $[0,T_{\mathrm{dur}}]$, and
$[0.02,0.12]T_{\mathrm{dur}}$, respectively, where
$T_{\mathrm{dur}}=(N-1)/f_s$.

\subsection{Mixing and Comparison}
\label{subsec:mixing_and_comparison}
Waveforms were centred and peak-scaled, with source amplitudes drawn
independently from low ($0.22$--$0.50$~rad), medium
($0.50$--$0.90$~rad), or high ($0.90$--$1.30$~rad) tiers.
Each family contained $10$, $20$, and $20$ cases in these tiers,
respectively. To satisfy the decorrelation assumption of
\eqref{eq:rss-loss}, the source matrix $\boldsymbol\Theta^{(0)}$
was symmetrically whitened and its peaks restored:
\begin{equation}
  \begin{aligned}
    \widetilde{\boldsymbol\Theta}
      &=\boldsymbol\Sigma^{-1/2}\boldsymbol\Theta^{(0)},\\
    \theta_m[n]
      &=A_m\frac{\widetilde\theta_m[n]}
        {\max_k|\widetilde\theta_m[k]|},
  \end{aligned}
  \label{eq:sim_whitening}
\end{equation}
where $\boldsymbol\Sigma=N^{-1}\boldsymbol\Theta^{(0)}
\boldsymbol\Theta^{(0)\top}$. All cases satisfied
$\max_{i\ne j}|\rho_{ij}|<0.01$.

Independent right-handed frames $\mathbf S,\mathbf R\in\mathrm{SO}(3)$
defined the ground-truth matrix $\mathbf A=\mathbf S^\top\mathbf R$.
Sources were composed in the order
$q_Q=q_{S_3}\otimes q_{S_2}\otimes q_{S_1}$ and expressed in the
observer frame as $q_R$. The observer angles were extracted
samplewise using \eqref{eq:thet_s1}--\eqref{eq:thet_s3},
with source-frame quaternion components and angle subscripts
replaced by their observer-frame counterparts. This preserved
the ordered rotational decomposition used in the RSS algorithm,
with the middle angle on its principal branch $[-\pi/2,\pi/2]$.
These three channels alone were supplied to RSS, PCA, ICA,
FastICA, and SOBI; the sources and $\mathbf A$ were retained
only as ground truth.

\subsection{Correlation Sensitivity}
\label{subsec:experiments_correlation}

To test violations of the decorrelation assumption, a further $800$
cases covered four families, $10$ replicates, and $20$ target
correlations $\rho\in\{0,0.05,\dots,0.95\}$. Whitened sources
were transformed to impose equicorrelation:
\begin{equation}
  \begin{aligned}
    \boldsymbol\Theta_\rho
      &=\mathbf C_\rho^{1/2}\widetilde{\boldsymbol\Theta},\\
    \mathbf C_\rho
      &=(1-\rho)\mathbf I_3+\rho\mathbf 1\mathbf 1^\top.
  \end{aligned}
  \label{eq:sim_equicorrelation}
\end{equation}
Peak restoration preserved the imposed correlations. Within each
family--replicate block, raw waveforms, amplitudes, record length, and
source and observer frames were fixed across $\rho$, isolating its
effect. The singular case $\rho=1$ was excluded. Performance was
assessed using mean absolute source correlation and NRMSE.

\subsection{Results}

\begin{figure*}[!tbp]
  \centering
  \includegraphics[width=\textwidth]{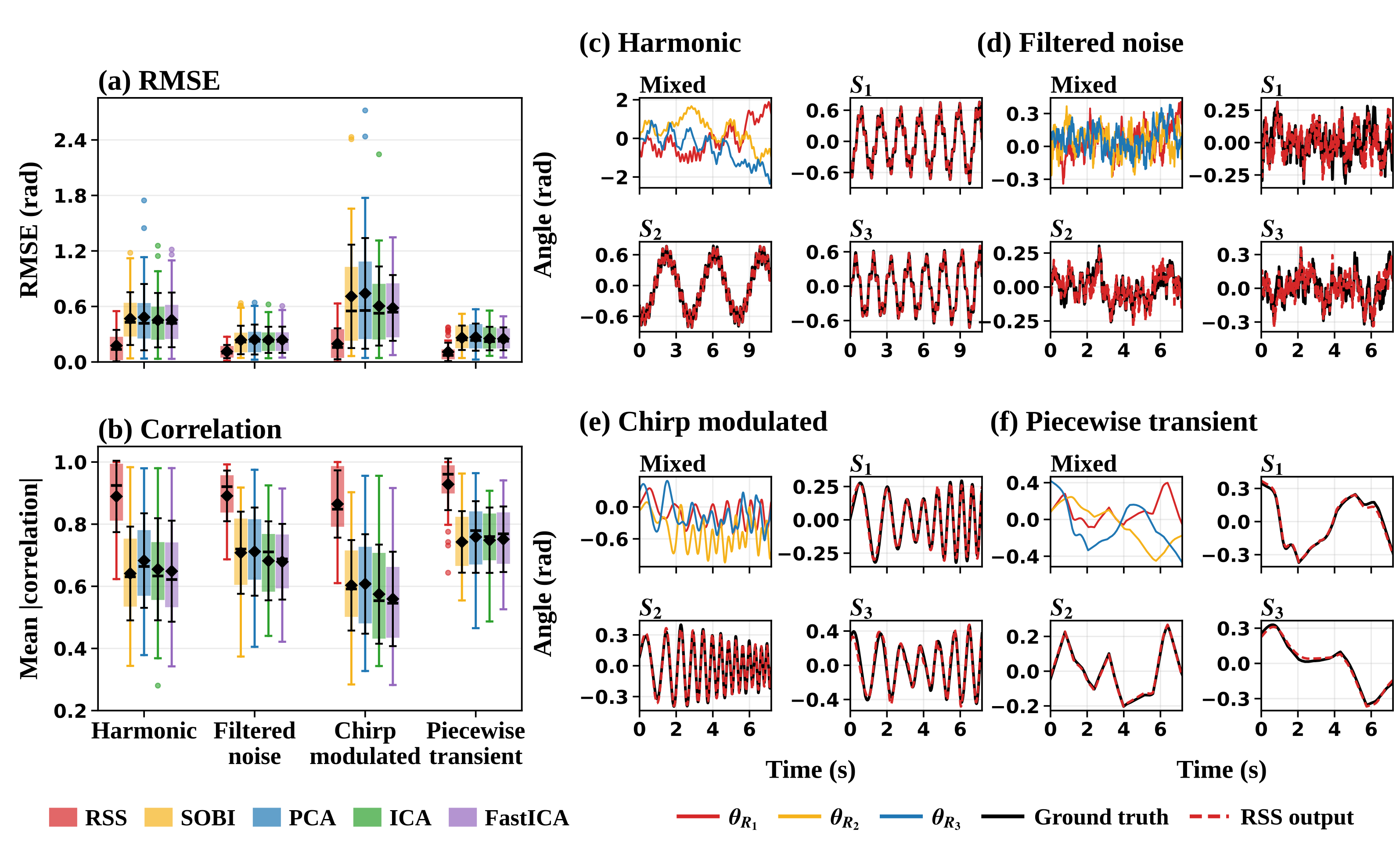}
  \caption{Synthetic source-recovery performance across 200 cases:
    (a) RMSE and (b) mean absolute source correlation for RSS and
    baseline methods; (c)--(f) representative mixed observations
    and RSS reconstructions for harmonic, filtered-noise,
    chirp-modulated, and piecewise-transient sources. Black and
    red dashed curves denote ground truth and RSS output,
    respectively.}
    \label{fig:simulation_results}
\end{figure*}

Figure~\ref{fig:simulation_results} shows that RSS achieves
higher source correlations and lower reconstruction errors
than the baseline methods across all four signal families.
The advantage is particularly pronounced for chirp-modulated
sources, for which the baselines exhibit their largest errors.
The representative reconstructions closely follow the
oscillatory, amplitude-varying, and transient features of the
ground-truth signals despite substantial mixing in the observer
channels. These results support the effectiveness of the
rotation-aware formulation under the imposed low inter-source
correlation condition, although the performance distributions
indicate that recovery quality varies between cases.

\begin{figure}[!tbp]
\centerline{\includegraphics[width=1.0\columnwidth]{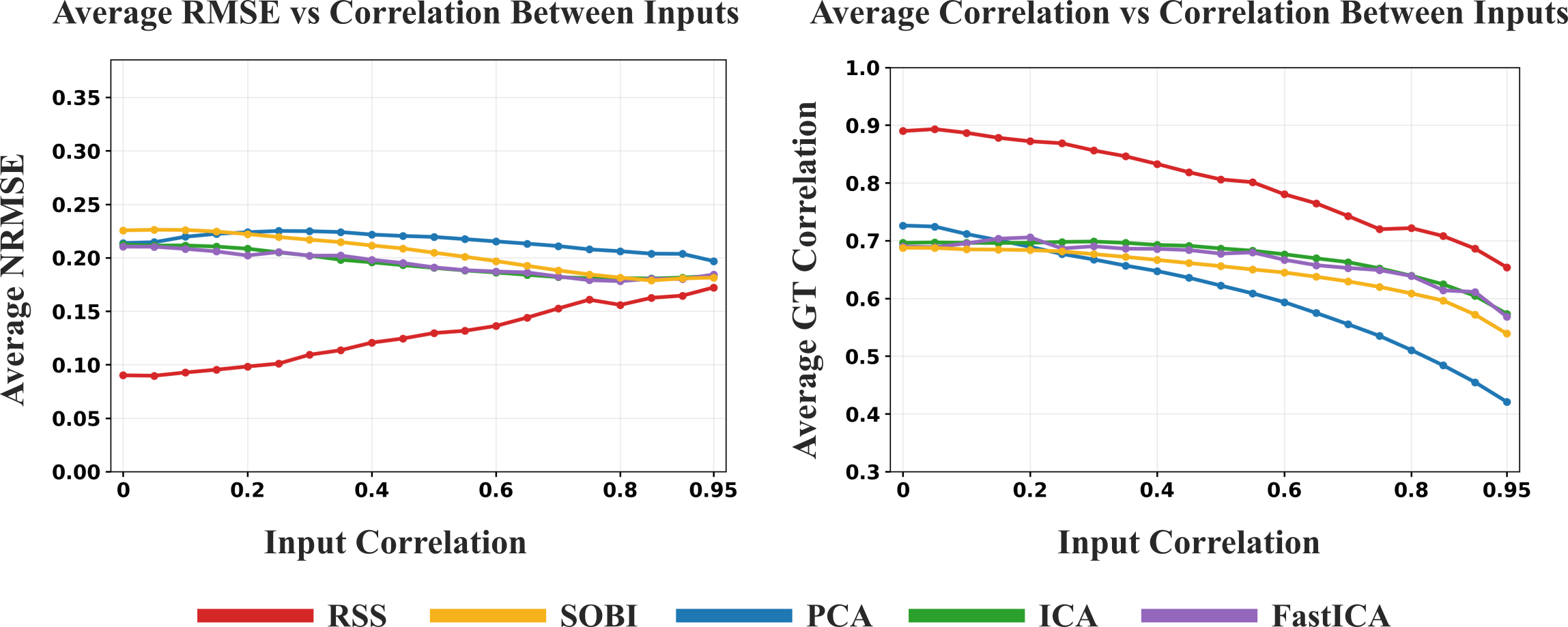}}
\caption{\footnotesize Results of the correlation sensitivity analysis described in section~\ref{subsec:experiments_correlation}}
\label{fig:correlation senistivity}
\end{figure}

As source correlation increases from $\rho=0$ to $0.95$, RSS's mean GT correlation decreases from approximately $0.89$ to $0.65$, while NRMSE rises from below $0.1$ to around $0.175$ as can be seen in Fig.~\ref{fig:correlation senistivity}. Baseline NRMSE remains largely unchanged despite declining GT correlation. This highlights the limitation of decorrelation for separating correlated sources: the objective in \eqref{eq:rss-loss} should instead exploit distinguishing source properties appropriate to the application.
\section{QArm Experiments}

\subsection{Data Collection Procedure}
\label{subsec:qarm_exp_data}

Practical validation used a Quanser QArm with a BMI120 six-axis IMU rigidly mounted at the gripper in a deliberately misaligned orientation. With the shoulder and gripper locked, the base, elbow, and wrist joints acted as the three rotational sources. In each 30-s test, every joint followed an independently seeded random multisine (2--5 sinusoids, 0.05--0.12~Hz), and the joint encoders, logged at 100~Hz, provided the ground-truth source angles. Only the gyroscope was supplied to the separation: a static bias was estimated from the first 1~s of stationary data, and the bias-corrected angular rates were integrated into three observer rotation channels, which were also processed by the baselines of Section~\ref{subsec:mixing_and_comparison}. Each recovered source was matched to one joint via absolute correlation, sign-corrected, and scored with the same correlation and NRMSE metrics as the synthetic evaluation.

\subsection{Results}

\begin{figure}[!tbp]
  \centering
  \includegraphics[width=1.0\columnwidth]{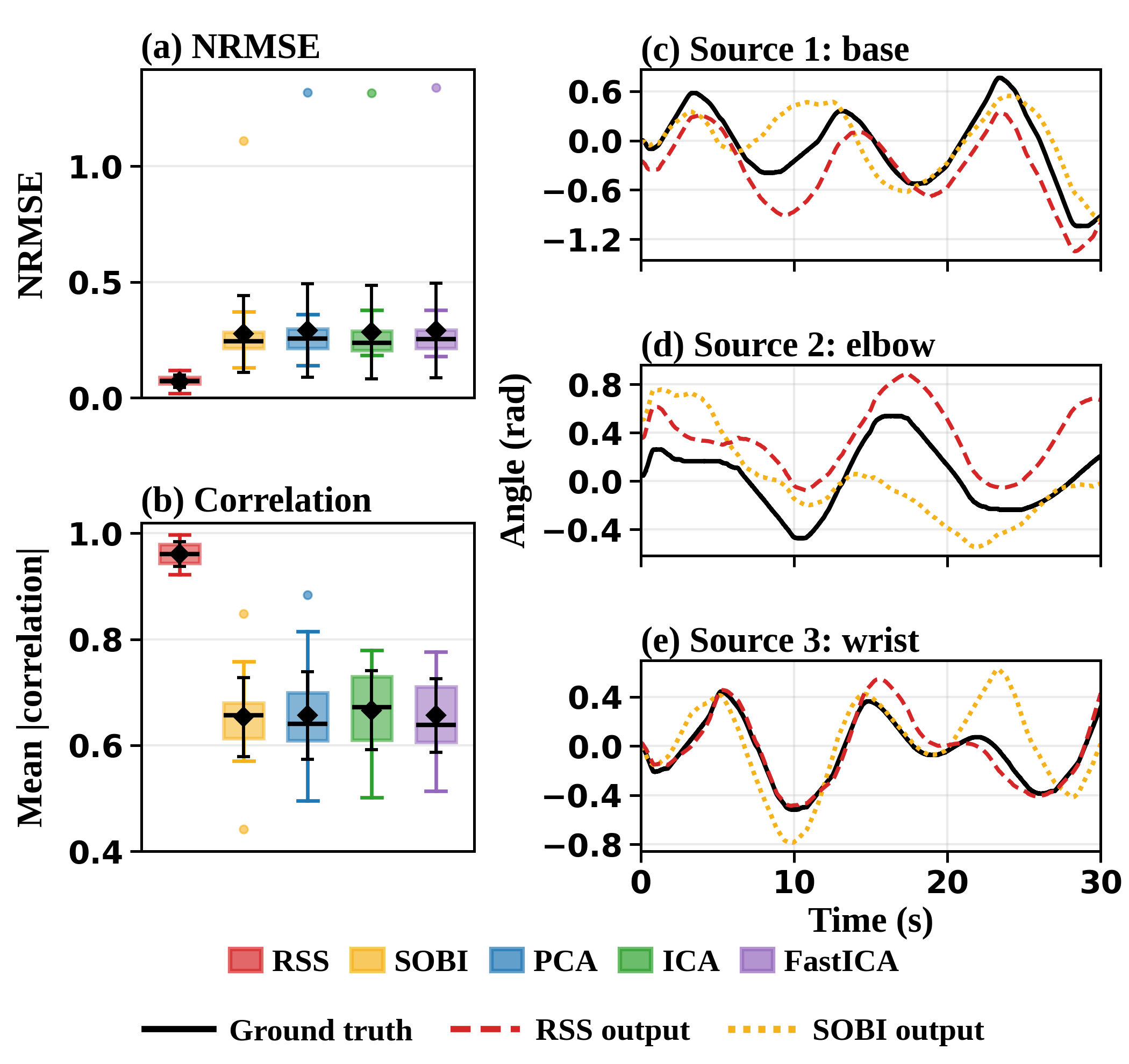}
    \caption{Source recovery from QArm IMU measurements:
    (a) NRMSE and (b) mean absolute source correlation for RSS
    and baseline methods; (c)--(e) representative base, elbow,
    and wrist trajectories comparing ground truth with RSS
    and SOBI reconstructions.}
    \label{fig:qarm_results}
\end{figure}

Figure~\ref{fig:qarm_results} shows that RSS achieves the
lowest NRMSE and highest source correlation in the QArm
experiments. The other baseline methods exhibit broadly similar
performance, with larger errors and lower correlations.
In the representative trajectories, RSS follows the temporal
variation of the base, elbow, and wrist rotations more closely
than SOBI, which introduces substantial waveform distortions.
Residual offsets remain evident in the RSS base and elbow
estimates, whereas the wrist reconstruction closely matches
both the shape and amplitude of the reference. Thus, strong
waveform correlation does not imply complete recovery of
absolute angular trajectories.
\section{Human Gait Experiments}

\subsection{Data Collection Procedure}

Human gait data were acquired using the synchronized multi-IMU
wearable platform described in~\cite{samarasekera2026synchronized}.
The platform records triaxial acceleration and angular velocity using
BMI120 six-axis IMUs, with timestamp synchronization across sensor
nodes.

The RSS evaluation used five walking trials recorded of the same subject wearing flat sandals. In each trial, the participant walked $20$ steps along a straight path, turned around, and walked a further $20$ steps forward along the return path at a self-selected, comfortable speed. Only strides from the straight outbound and return segments were analyzed, the turn and surrounding deceleration and acceleration steps were excluded.

\subsection{Ethical Clearance}
Data collection for this study was approved by the Ethics Review Committee of the Faculty of Engineering, University of Peradeniya (Ethical Clearance No: ERC/FoE/2025/001). In addition, informed consent was obtained from the participant before the experiments.

\subsection{Joint Kinematics and Normative Optical Reference}
\label{sec:gait_opensense}

Joint angles were estimated using OpenSense inverse kinematics
(IK) in OpenSim 4.6~\cite{alborno2022opensense,delp2007opensim}
with a generic, unscaled Rajagopal
model~\cite{rajagopal2016fullbody}. IK minimized weighted squared
angular discrepancies between input orientations and virtual IMU
frames on the pelvis and bilateral femur, tibia, and calcaneus.
Upper-body, subtalar, and metatarsophalangeal coordinates were
locked; model limits were retained, with one rotational degree
of freedom per knee and ankle. Evaluated coordinates were
bilateral hip flexion, adduction, and internal rotation;
knee flexion; and ankle dorsiflexion.

Three conditions were compared: integration alone, SSA only,
and SSA plus RSS. SSA~\cite{Golyandina_2020} used a $2$-s
embedding window. SSA-only applied multichannel SSA to
quaternion-log orientations, removing components with fewer
than two zero crossings or turning points. RSS filtered
individual integrated gyroscope channels, removing components
with fewer than five zero crossings or turning points and
retaining the $20$ leading non-drift components.
Baseline IK used nominal sensor-to-segment offsets and two
equally weighted IMUs per thigh and shank; RSS used one per
segment. RSS modes were assigned to anatomical axes by amplitude
and composed about an upright base pose. Comparisons therefore
assess complete processing pipelines.

The normative optical reference comprised Visual3D-derived
joint angles from $42$ healthy adults during comfortable-speed
overground walking in WBDS~\cite{fukuchi2018wbds}.
Curves were mapped to OpenSim coordinates and sign conventions
and averaged equally across subjects; bands show the pointwise
mean $\pm1$ standard deviation.

Heel strikes from raw shank gyroscopes were shared across
conditions, with identical valid strides interpolated to
$101$ points over $0$--$100\%$ of the gait cycle.
Per-stride Pearson correlations with the reference mean were
Fisher-$z$ averaged within and then across recordings.
Evaluation included $65$ left and $61$ right strides from
five recordings across two sessions. RSS source polarities
maximized agreement with the same template per bout.
Results therefore measure reference-assisted normative agreement;
synchronized participant-specific optical measurements
were unavailable.

\subsection{Results}
\label{subsec:gait_exp_results}

\begin{figure*}[!tbp]
  \centering
  \includegraphics[width=\textwidth]{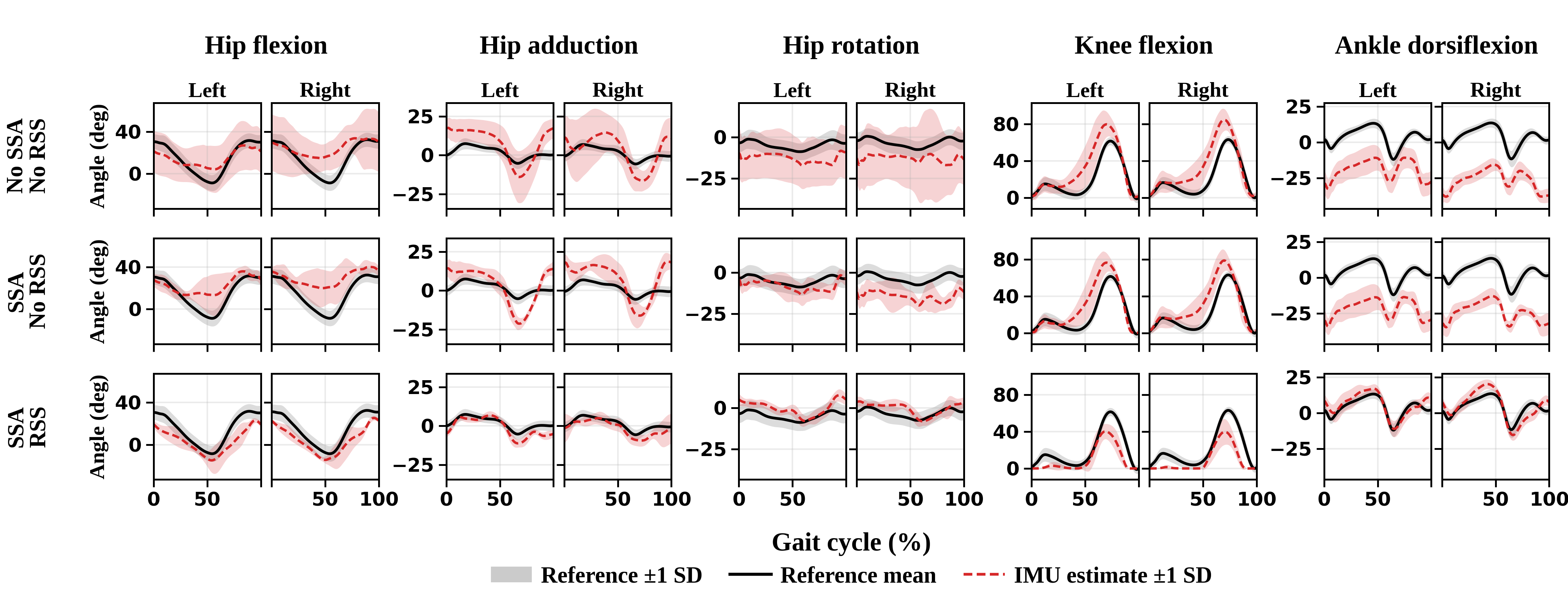}
    \caption{Gait-cycle-normalized bilateral joint angles for the selected subject (65 left and 61 right strides). Rows show processing without SSA or RSS, with SSA only, and with SSA plus RSS. Red dashed curves show mean IMU estimates, with shaded bands indicating $\pm1$ SD across strides. Black curves and grey bands show the WBDS normative mean $\pm1$ SD across 42 healthy adults.}
    \label{fig:gait_results}
\end{figure*}

\begin{table}[!tbp]
\centering
\caption{Pearson correlation of the subject's IMU-based joint-angle waveforms with the WBDS normative template (five recordings, 65 left and 61 right gait cycles).}
\label{tab:gait_corr_p01}
\small
\setlength{\tabcolsep}{3pt}
\renewcommand{\arraystretch}{1.15}
\begin{tabular*}{\columnwidth}
  {@{\extracolsep{\fill}}lccc@{}}
\toprule
Joint angle
  & \shortstack{No SSA\\No RSS}
  & \shortstack{SSA\\No RSS}
  & \shortstack{SSA\\+ RSS} \\
\midrule
Hip flexion
  & 0.80 & 0.77 & \textbf{0.89} \\
Hip adduction
  & 0.75 & 0.76 & \textbf{0.85} \\
Hip rotation
  & 0.10 & 0.24 & \textbf{0.64} \\
Knee flexion
  & \textbf{0.92} & \textbf{0.92} & 0.91 \\
Ankle dorsiflexion
  & 0.58 & 0.67 & \textbf{0.86} \\
\midrule
All coordinates
  & 0.71 & 0.73 & \textbf{0.85} \\
\bottomrule
\end{tabular*}
\end{table}

Figure~\ref{fig:gait_results} shows improved agreement with
the normative gait template for most coordinates when using
SSA plus RSS. As summarized in Table~\ref{tab:gait_corr_p01},
the aggregate correlation increases from $0.71$ without
processing and $0.73$ with SSA alone to $0.85$ with SSA plus
RSS. The largest improvements occur in hip rotation
($0.10/0.24$ to $0.64$) and ankle dorsiflexion
($0.58/0.67$ to $0.86$). Hip flexion and adduction also
improve, while knee correlation decreases slightly from
$0.92$ to $0.91$, accompanied by an attenuated swing-phase
flexion peak. These findings describe agreement of the complete
processing pipelines with normative gait patterns. Since the
template also informed RSS source-polarity selection, they
represent reference-assisted waveform agreement.

\section{Discussion}
\label{sec:discussion}

RSS demonstrates how orthogonal rotational sources can be recovered from misaligned observer signals through a linear change of basis applied to the vector part of the compounded quaternion representation. This provides an avenue for applying blind source separation (BSS) principles to recover latent rotational source signals. The formulation further establishes that the unmixing matrix belongs to the special orthogonal group $\mathrm{SO}(3)$. Consequently, the matrix can be parameterized by just three parameters, narrowing the search space and reducing the computational burden of optimization.

The four synthetic signal families represent a range of real-world rotational motions, from rhythmic movements such as human gait to disjoint rotations such as robotic movements. Across these synthetic experiments, RSS achieves lower RMSE and higher correlation values than the evaluated state-of-the-art BSS algorithms. The practical experiments further demonstrate the suitability of RSS for recovering latent rotational source signals from misaligned IMU measurements. The QArm results mirror the synthetic findings, with RSS achieving the lowest NRMSE and the highest correlation compared to other methods.

In the human gait experiments, the SSA-plus-RSS pipeline improves correlation with the gait template from $0.73$ to $0.85$, while reducing variability between steps. The contribution of RSS is particularly evident when analyzing complex joints, such as the hip joint. Due to the high degree of freedom of the hip joint the affects of the misaligned observer can be clearly seen in when comparing the Hip flexion and Hip adduction results in Fig~\ref{fig:gait_results} where when RSS is not used the adduction angle signals seem to get mixed with the flexion angle signals. Furthermore, adding RSS reduces the stepwise variance significantly for all joint angles and reduces the drift caused by signal mixing specially in the ankle angle signal.

The correlation-sensitivity experiments identify a central limitation of RSS: successful recovery depends on whether the separation criterion captures a distinguishing property of the physical sources. Increasing source correlation reduces the suitability of the current decorrelation objective, highlighting that decorrelation may not be the most appropriate separation criterion for every scenario.

\section{Conclusion}
\label{sec:conclusion}

This paper formulates RSS as a geometrically constrained source-separation problem for recovering constituent rotations from observations made in a misaligned orthonormal frame. An $\mathrm{SO}(3)$-constrained linear change of basis of the quaternion vector part provides the foundation for source-angle reconstruction. Synthetic experiments demonstrate higher source correlations and lower reconstruction errors than the tested SOTA BSS algorithms. These results are further supported practical experiments involving a QArm robotic platform where RSS achieved similar results to the simulation experiments and a single-participant gait study, where the complete pipeline increases aggregate correlation with normative kinematics from $0.73$ for the filtered baseline to $0.85$ under reference-assisted polarity selection. These results support the feasibility of RSS, while the sensitivity analysis highlights the need for an objective based on distinguishing properties of the underlying rotational sources.

\end{document}